\documentclass[journal,draft,onecolumn,12pt]{IEEEtran}
\usepackage{amsfonts,color,morefloats}
\usepackage{amssymb,amsmath,latexsym,amsthm}
\usepackage{float}
\usepackage{algorithm}
\usepackage{algorithmic}
\usepackage{multirow,tabu}
\usepackage{nicematrix} 
\usepackage{amsmath}    
\usepackage{multirow, bigdelim} 
\usepackage{enumitem}   

\newcommand{\C}{{\mathcal{C}}}

\newcommand{\D}{{\mathcal{D}}}

\newtheorem{theorem}{Theorem}
\newtheorem{lemma}[theorem]{Lemma}
\newtheorem{proposition}[theorem]{Proposition}
\newtheorem{corollary}[theorem]{Corollary}

\newtheorem{example}[theorem]{Example}
\newtheorem{remark}[theorem]{Remark}
\definecolor{myred}{RGB}{255,0,0}

\begin{document}
{
\title{Two generic constructions for optimal binary linear complementary pairs via Griesmer codes \thanks{
  This work was supported by the National Natural Science Foundation of China (No. 62372247). 
}
}

\author{Yansheng Wu,\thanks{Y. Wu is with the School of Computer Science, Nanjing University of Posts and Telecommunications, Nanjing, 210023, China. 
 Email: yanshengwu@njupt.edu.cn.} 
\and  Jong Yoon Hyun$^*$\thanks{
J. Y. Hyun is with the Konkuk University, Glocal Campus, 268 Chungwon-daero Chungju-si Chungcheongbuk-do 27478, South Korea, Email: hyun33@kku.ac.kr.}
}

\date{\today}
\maketitle
{
\begin{abstract}
Linear complementary pairs (LCPs) of codes have attracted considerable attention in coding theory. Recently, G\"uneri constructed an infinite
family of optimal binary LCPs from Solomon--Stiffler codes, showing
that for every \(k\ge5\) and
\(d\ge\lceil (k-1)/2\rceil 2^{k-1}\), there exist optimal binary LCPs
of length \(g_2(k,d)\) with security parameter \(d\), where \(g_2(k,d)\) denotes the Griesmer bound. To prove it, he use the Baumert--McEliece lower bound \(d\ge\lceil (k-1)/2\rceil 2^{k-1}\) for the exitence of Solomon--Stiffler codes. 

In this paper, we develop two generic constructions of optimal binary LCPs from binary Griesmer codes. The first generic construction is a simplex-lifting method. We prove that for
every \(k\ge4\) and every binary Griesmer code
\([g_2(k,d_0),k,d_0]\) can be lifted to an optimal binary
\([g_2(k,d_0+2^{k-1}),k]\) LCP with security parameter
\(d_0+2^{k-1}\), and that this construction can be iterated indefinitely.

The second generic construction combines the simplex-lifting construction with an existence
bound for replicated simplex, Solomon--Stiffler, or Belov codes. We first improve the Baumert--McEliece lower bound, proving that for every
\(k\ge4\) and every \(d\ge(\mu(k)-1)2^{k-1}\) with
\(\mu(k)=\bigl\lceil(\sqrt{8k+1}-3)/2\bigr\rceil\), there exists a binary Griesmer code that is a replicated simplex code, a
Solomon--Stiffler code, or a Belov code. Applying the simplex-lifting construction then yields the second generic construction: For every \(k\ge4\) and
every \(d\ge\mu(k)2^{k-1}\), there exists an optimal binary \([g_2(k,d),k]\) LCP with security parameter \(d\). Our second construction generalizes G\"uneri's results and provides a flexible framework for constructing further optimal binary LCPs with a wider range of security parameters than those of G\"uneri.
\end{abstract}
}
}

\section{Introduction}\label{sec:introduction}



For a positive
integer \(n\), the Hamming weight \(\operatorname{wt}(x)\) of a vector
\(x\in\mathbb F_2^n\) is the number of its nonzero coordinates, and
the Hamming distance between \(x,y\in\mathbb F_2^n\) is
\(\operatorname{wt}(x-y)=\operatorname{wt}(x+y)\). A binary linear code \(\C\) of length \(n\) and dimension \(k\) is a
\(k\)-dimensional subspace of \(\mathbb F_2^n\).  The elements of
\(\C\) are called codewords.  The minimum distance of \(\C\) is
\[
d(\C)=\min\{\operatorname{wt}(c):c\in\C,\ c\ne\mathbf 0\},
\]
and we say that \(\C\) has parameters \([n,k,d]\).  
The Euclidean dual of \(\C\) is
\[
\C^\perp=\{y\in\mathbb F_2^n: x\cdot y=0 \text{ for all }x\in\C\},
\]
where \(x\cdot y=\sum_{i=1}^n x_iy_i\) denotes the standard inner
product over \(\mathbb F_2\).  The dual \(\C^\perp\) is a binary
linear code of length \(n\) and dimension \(n-k\).

Two codes $\mathcal{C}_1$ and  $\mathcal{C}_2$ are permutation-equivalent if $\mathcal{C}_1$ can be derived from 
 $\mathcal{C}_2$ by applying a suitable coordinate permutation \cite{HP03}. 

Linear complementary pairs (LCPs) of codes have become an active topic in coding theory and its applications.  For binary linear codes $\C$ and $\D$ of length $n$ with
$
\dim \C=k,
\dim \D=n-k,
$
the pair $(\C,\D)$ is called a linear complementary pair if
$
\C\cap \D=\{\mathbf 0\},
$
or equivalently, if
$
\C\oplus \D=\mathbb F_2^n.
$
The security parameter of $(\C,\D)$ is defined { \cite{Carlet18}} by
\[
d_{\operatorname{sec}}(\C,\D)
=
\min\{d(\C),d(\D^\perp)\},
\]
and the pair is called optimal if
$
d_{\operatorname{sec}}(\C,\D)=d_L(n,k),
$
where $d_L(n,k)$ denotes the largest minimum distance among binary linear $[n,k]$ codes.  LCPs are closely related to linear complementary dual (LCD) codes, which correspond to the special case $\D=\C^\perp$ and have attracted considerable attention due to their connections with cryptography and coding theory; see, for example, \cite{c21}--\cite{Carlet19}.  LCPs of codes over finite fields, rings, and related algebraic structures have been investigated in \cite{Carlet18,Choi23,G19, H21,Li25,Lixia,L22,L231,L232}.  In particular, optimal binary LCPs and related open problems have recently received special attention \cite{Choi23,Li25,Lixia}.

The Griesmer bound is one of the most fundamental upper bounds in coding theory.  For positive integers $k$ and $d$, the binary Griesmer function is defined by
\[
g_2(k,d)
=
\sum_{i=0}^{k-1}
\left\lceil\frac{d}{2^i}\right\rceil.
\]
Every binary linear $[n,k,d]$ code satisfies
$
n\ge g_2(k,d),
$
and a code meeting this bound is called a Griesmer code \cite{HP03,G}.  Important families of Griesmer codes include replicated simplex codes \cite{HP03}, Solomon-Stiffler codes \cite{S65}, and the Belov codes \cite{B74,B742}; {for a new Griesmer code,} see also \cite{T83}.  Belov codes form a generalized class of Solomon-Stiffler codes and provide additional Griesmer codes for many parameter sets.

Recently, Güneri \cite{G23} constructed a family of optimal binary LCPs from Solomon-Stiffler codes.  He use Baumert and McEliece's \cite{BM73} result that for any $k\geq1$ and $d \ge \left\lceil \frac{k-1}{2}\right\rceil 2^{k-1}$, there exists a binary $[g(k,d),k,d]$ Solomon--Stiffler code. 

\textbf{Result A} (\cite{G23}). For every $k\ge5$ and
\[
d\ge
\left\lceil\frac{k-1}{2}\right\rceil 2^{k-1},
\]
there exists an optimal binary $[g_2(k,d),k]$  LCP with security parameter $d$. 

In this paper, we develop a different and more flexible approach to derive two families of optimal LCPs from Griesmer seed codes. Instead of analyzing the internal structure of the Solomon–Stiffler construction used by Güneri, we show first that any binary Griesmer code can serve as a seed and be lifted to an optimal binary LCP by adjoining exactly one simplex code block. The main contributions of the paper are summarized as follows.

\begin{enumerate}
\item We prove a simplex-lifting theorem (Theorem \ref{thm:simplex-lifting}): 
\\For every $k\ge4$ and every binary Griesmer code
$
[g_2(k,d_0),k,d_0]
$
can be lifted to an optimal binary
$
[g_2(k,d_0+2^{k-1}),k]
$
LCP with security parameter $d_0+2^{k-1}$.  

To establish the simplex-lifting theorem, we require two preliminary results: the existence of disjoint column transpositions (Lemma \ref{lem13}) and the nonsingularity criterion (Proposition  \ref{thm:symmetric-completion}). 
Iterating the simplex-lifting construction (Corollary \ref{cor:iterated-lifting}) yields optimal binary
$
[g_2(k,d_0+s2^{k-1}),k]
$
LCPs with security parameter $d_0+s2^{k-1}$ for all integer $s\ge1$. 
{ This infinite sequence
of optimal binary LCPs with security parameters
\[
d_0+2^{k-1},\quad
d_0+2\cdot2^{k-1},\quad
d_0+3\cdot2^{k-1},\ldots.
\]    
has common difference $2^{k-1}$ as an arithmetic progression for any Griesmer seed code.}

\item { Recall from \textbf{Result A} that Güneri constructed optimal binary LCPs with an infinite sequence of security parameters whose common difference is one, using the Baumert--McEliece existence of Solomon--Stiffler codes \cite{BM73} through the bound $d \ge \left\lceil \frac{k-1}{2}\right\rceil 2^{k-1}$ for any $k$.

We construct Güneri-type optimal binary LCPs by restricting our attention to replicated simplex, Solomon--Stiffler, or Belov codes as Griesmer seed codes. We first improve the Baumert--McEliece lower bound $d \ge \left\lceil \frac{k-1}{2}\right\rceil 2^{k-1}$ to $d \ge (\left\lceil \frac{\sqrt{8k+1}-3}{2}\right\rceil-1) 2^{k-1}$ for any $k\geq4$ on replicated simplex, Solomon--Stiffler, or further Belov codes. Then we establish the Güneri-type result (Theorem \ref{thm:uniform-threshold}) using the simplex-lifting theorem, which states that:

Let $k\ge4$. Then for every positive integer $d\ge\left\lceil
\frac{\sqrt{8k+1}-3}{2}
\right\rceil2^{k-1}$, there exists an optimal binary $[g_2(k,d),k]$ LCP with security parameter $d$.

Our second construction generalizes Güneri's results and provides a flexible framework for constructing further optimal binary LCPs over a wider range of security parameters than Güneri's construction.
} 
\end{enumerate}
{


The remainder of the paper is organized as follows. Section~\ref{sec:preliminaries} recalls the Griesmer bound, binary simplex codes, Solomon–Stiffler and Belov codes, and the systematic criterion for LCPs. Section~\ref{sec:completion} develops the linear-algebraic mechanism of column transpositions (the disjoint-pair realization lemma) and establishes the nonsingularity criterion used in the lifting argument. Section~\ref{sec:lifting} proves the simplex-lifting theorem together with its iterated version, and illustrates the proof with an explicit example in dimension four. Section~\ref{sec:threshold} improves the Baumert–McEliece bound and combines it with the simplex-lifting theorem to obtain a Güneri-type construction. We illustrate a numerical comparison to Güneri's optimal binary LCPs by Solomon–Stiffler codes with our Güneri-type construction. Section~\ref{sec:conclusion} concludes the paper.

}

\section{Preliminaries}\label{sec:preliminaries}
Throughout this paper, all vector spaces, matrices, and linear codes
are defined over the binary field $\mathbb F_2$.  

\subsection{Three classes of Griesmer Codes}

It is well-known that every binary Griesmer code is both distance-optimal for its length and dimension-optimal for its dimension. In this subsection, we will recall three classes of Griesmer codes.





The following translation identity for the Griesmer function will be
fundamental in the sequel.

\begin{lemma}
\label{lem:griesmer-translation}
For every positive integer $k$, every positive integer $d$, and every
integer $s\ge0$,
\[
g_2\bigl(k,d+s2^{k-1}\bigr)
=
g_2(k,d)+s(2^k-1).
\]
\end{lemma}

\begin{proof}
For $0\le i\le k-1$, the number $s2^{k-1-i}$ is an integer.  Hence
\[
\begin{aligned}
g_2\bigl(k,d+s2^{k-1}\bigr)
&=
\sum_{i=0}^{k-1}
\left\lceil
\frac{d+s2^{k-1}}{2^i}
\right\rceil=
\sum_{i=0}^{k-1}
\left(
\left\lceil\frac{d}{2^i}\right\rceil
+s2^{k-1-i}
\right)\\
&=
g_2(k,d)
+
s\sum_{i=0}^{k-1}2^{k-1-i}=
g_2(k,d)+s(2^k-1).
\end{aligned}
\] This completes the proof.
\end{proof}


Next we will recall three classes of Griesmer codes, including   binary Simplex codes, Solomon-Stiffler codes, and Belov codes.

Let $S_k$ denote the $k\times(2^k-1)$ matrix whose columns are all
nonzero vectors of $\mathbb F_2^k$, each occurring exactly once.
The matrix $S_k$ generates the binary simplex code with parameters
$
[2^k-1,k,2^{k-1}].
$ 


\begin{lemma}
\label{lem:simplex-properties}
Let $S_k$ be a binary simplex generator matrix. For every $A\in\operatorname{GL}(k,2)$, the columns of $AS_k$
are again precisely the nonzero vectors of $\mathbb F_2^k$.
Consequently, $AS_k$ differs from $S_k$ only by a column permutation.


\end{lemma}

\begin{proof}

An invertible linear transformation
$x\longmapsto Ax$
permutes $(\mathbb F_2^{k})^*$.  Hence the columns of $AS_k$
are exactly the same set of nonzero vectors, possibly in a different
order.
\end{proof}

For an integer $h\ge1$, we write
\[
S_k(h)
=
[
\underbrace{S_k\mid S_k\mid\cdots\mid S_k}_{h\text{ copies}}
].
\]
It generates a replicated simplex code with parameters
$
[h(2^k-1),k,h2^{k-1}].
$
By Lemma~\ref{lem:griesmer-translation}, { this code meets the Griesmer bound.}

Let
\[
F=\bigcup_{i=1}^{t}U_i,
\qquad
1\le u_1<u_2<\cdots<u_t<k.
\]
For each \(i=1,\dots,t\), let \(U_i\) be a subspace of \(\mathbb F_2^k\) with
$
\dim_{\mathbb F_2}U_i=u_i.
$
By saying that \(U_1,\dots,U_t\) are \emph{disjoint subspaces}, we mean that they intersect trivially.



\begin{lemma}\label{lem2} (\cite{B74, S65})
{ If $1 \leq u_1 < u_2 < \cdots < u_t < k$
 with $\sum_{i=1}^{t}u_i\le hk$}, then ${G} = [S_{k}(h) \setminus F]$ generates  a binary Solomon-Stiffler code with parameters
\begin{equation}\label{eqss}
    [n,k,d]=[ h(2^k - 1) - \sum_{i = 1}^{t} (2^{u_i} - 1),k,
 h2^{k - 1} - \sum_{i = 1}^{t} 2^{u_i - 1}].
\end{equation}
This code meets the Griesmer bound.
\end{lemma}

Let $F_1 = W \setminus A,$ where $W$ is a subspace of $\mathbb{F}_2^k$ with $\dim W = \theta \geq 3$, $A \subset W$, $\theta - 1 < |A| \leq \theta + 1$ and any set of $\leq \theta$ points in $A$ are linearly independent. Belov codes additionally remove $F_1 = W \setminus A$, which yield a larger family of parameters that covers cases unreachable by Solomon-Stiffler codes.

\begin{lemma}\label{lem3}(\cite{B74, T92})
If $3\le \theta\le u_1<\cdots< u_t<k$
 with $\sum_{i=1}^{{min}\{h+1,t\}}u_{t+1-i}\le hk$ and $F \cap F_1 = \emptyset$, then ${G} = [S_{k}(h) \setminus (F \cup F_1)]$ generates a binary Belov code with parameters
\begin{equation}
    [n,k,d]=[h(2^k - 1) - \sum_{i = 1}^{t} (2^{u_i} - 1) - \sum_{i = 1}^{\theta - 2} ( 2^{i + 1} - 1 )- \varepsilon,k,h2^{k - 1} - \sum_{i = 1}^{t} 2^{u_i - 1} - \sum_{i = 1}^{\theta - 2} 2^{i} - \varepsilon]
\end{equation}
where $0 \leq \varepsilon = \theta + 1 - |A| \leq 1$ and $F$ was defined above.
This code meets the Griesmer bound.
\end{lemma}

The following example will be  used in subsequent sections to confirm our main results.
\begin{example}
    {\rm
    Work in $\mathbb F_2^6$ with
standard basis $e_1,\dots,e_6$, and recall the Belov parameters of
Lemma~\ref{lem3} with $h=1$, $k=6$ as follows:
\[
n=63-\sum_i(2^{u_i}-1)-\sum_{j=1}^{\theta-2}(2^{j+1}-1)-\varepsilon,
\qquad
d=32-\sum_i2^{u_i-1}-\sum_{j=1}^{\theta-2}2^{j}-\varepsilon,
\]
where $\varepsilon=\theta+1-|A|\in\{0,1\}$.

\smallskip
1) \noindent{$[44,6,21]$ Belov code.}
Take
$
U_1=\langle e_1,e_2,e_3,e_4\rangle\ (\dim 4),
W=\langle e_1,e_5,e_6\rangle\ (\dim\theta=3),
$
and
$
A=\{e_1,\,e_5,\,e_6\}\subset W, (|A|=3,\ \varepsilon=1).
$
Then $F=U_1$ contributes $15$ deleted columns and
\[
F_1=W\setminus A
=\{e_1{+}e_5,\ e_1{+}e_6,\ e_5{+}e_6,\ e_1{+}e_5{+}e_6\}
\]
contributes $4$.  Since $U_1\cap W=\langle e_1\rangle$ and
$e_1\in A$, the nonzero parts of $F$ and $F_1$ are disjoint; the three
points of $A$ are linearly independent; and
$u_1=4\le hk=6$.  Hence the Belov assumption hold, and deleting the
$19$ columns indexed by $F\cup F_1$ from $S_6$ yields
$n=63-15-4=44$ and $d=32-2^{3}-2^{1}-1=21.$

\smallskip
2) \noindent{$[45,6,22]$ Belov code.}
Keep the same $U_1=\langle e_1,e_2,e_3,e_4\rangle$ and
$W=\langle e_1,e_5,e_6\rangle$, but replace $A$ by
\[
A=\{e_1,\,e_5,\,e_6,\,e_1{+}e_5{+}e_6\}\subset W
\qquad(|A|=4,\ \varepsilon=0).
\]
Now
$
F_1=W\setminus A=\{e_1{+}e_5,\ e_1{+}e_6,\ e_5{+}e_6\}
$
contributes $3$ deleted columns.  Again
$U_1\cap W=\langle e_1\rangle$ with $e_1\in A$, and any $3$ of the
$4$ points of $A$ are linearly independent (the coefficient of $e_6$
forces the third scalar to vanish, after which $e_1$ and $e_5$ force
the remaining ones).  Deleting the $18$ columns indexed by
$F\cup F_1$ from $S_6$ therefore yields
$n=63-15-3=45$ and $d=32-2^{3}-2^{1}-0=22.
$

    }
\end{example}

The following existence criterion unifies the parameter ranges covered by the Solomon–Stiffler and Belov constructions. 
\begin{lemma}
    (\cite[Theorem 3]{B742}, \cite{T83})
\label{thm:ss-belov}
Let
$
d
=
h2^{k-1}
-
\sum_{i=1}^{t}2^{u_i-1},
1\le u_1<\cdots<u_t<k.
$
A binary Griesmer code with parameters
$
[g_2(k,d),k,d]
$
of Solomon-Stiffler or Belov code exists if at least one of the
following conditions holds:
\begin{enumerate}
\item
$
\sum_{i=1}^{\min\{h+1,t\}}
u_{t+1-i}
\le hk;
$

\item
$
u_{i+1}-u_i=1 \mbox{ with }
1\le i<t,
$
and
$
u_1\in\{1,2\}.
$
\end{enumerate}
\end{lemma}
{
The first condition in Lemma~\ref{thm:ss-belov} will be characterized to improve the Baumert--McEliece lower bound $d \ge \left\lceil \frac{k-1}{2}\right\rceil 2^{k-1}$ to $d \ge (\left\lceil \frac{\sqrt{8k+1}-3}{2}\right\rceil-1) 2^{k-1}$ for any $k\geq4$ on replicated simplex, Solomon--Stiffler, or Belov codes. Then we establish the Güneri-type result 
(Theorem \ref{thm:uniform-threshold}).
}


\subsection{Linear Complementary Pairs}

{
We now record the systematic criterion for an LCP used in our simplex-lifting construction (Theorem \ref{thm:simplex-lifting}).}

\begin{lemma}\cite[Proposition 13]{Choi23}
\label{lem:lcp-criterion}
Let $\C$ and $\D$ be binary linear codes generated, respectively, by
$
G=[I_k:M]
$
and
$
H=[N:I_{n-k}],
$
where
$
M\in\mathbb F_2^{k\times(n-k)}
$
and
$
N\in\mathbb F_2^{(n-k)\times k}.
$
Then $(\C,\D)$ is an LCP if and only if
$
I_k+MN
$
is nonsingular.
\end{lemma}





\begin{corollary}
\label{cor:dual-equivalent}
Let
$
G=[I_k:M]
$
generate $\C$.  Suppose that $\D$ is generated by
$
H=[N:I_{n-k}]
$
and that
$
N^T=\sigma(M)
$
for some column permutation $\sigma$ of $M$.  Then
$
\D^\perp \mbox{ and } \C
$
are permutation-equivalent.   In particular,
$
d(\D^\perp)=d(\C).
$
\end{corollary}

\begin{proof}
Note that $\D^\perp$ is generated by
$
[I_k:N^T]
=
[I_k:\sigma(M)].
$
This matrix is obtained from
$
[I_k:M]
$
by applying the same coordinate permutation $\sigma$ to the last
$n-k$ coordinates while fixing the first $k$ coordinates.
Therefore $\D^\perp$ and $\C$ are permutation-equivalent.
\end{proof}

\subsection{Our Strategy of the Construction}
{
The preceding observations reduce the construction of an optimal LCP from a Griesmer code to the following matrix problem.

To apply Lemma \ref{lem:lcp-criterion}, we begin with a generator matrix $G=[I_k:M]$ of a binary Griesmer code $\C$, called a Griesmer seed code. We seek a column permutation
$\sigma$ of $M$ (Lemma \ref{lem:disjoint-pairs}) such that
$
I_k+M\sigma(M)^T
$
is non-singular.

Define $N^T=\sigma(M)$ and let $\D$ be generated by
$
[N:I_{n-k}].
$
Lemma~\ref{lem:lcp-criterion} shows that $(\C,\D)$ is an LCP,
and Corollary~\ref{cor:dual-equivalent} gives
$d(\D^\perp)=d(\C).$ Then the resulting LCP is optimal by the argument in \cite{G23} whenever $\C$ is a Griesmer code.

Consequently, the remaining problem is to ensure the non-singularity of $I_k+M\sigma(M)^T$ without changing the Griesmer seed code $\C$. In the next section, we solve this non-singularity problem (Theorem \ref{prop:lcp-completion}) by finding a suitable column permutation $\sigma$.
}


\section{Column Transpositions and Nonsingularity Criterion}
\label{sec:completion}
In this section, we develop the linear-algebraic mechanism underlying
our LCP construction.  Let
$
G=[I_k:M]
$
be a systematic generator matrix of a binary linear code.  As explained in
Section~\ref{sec:preliminaries}, it is sufficient to find a column
permutation $\sigma$ of $M$ such that
$
I_k+M\sigma(M)^T
$
is non-singular.

We first determine precisely how column transpositions modify the
matrix product $MM^T$.  We then prove a nonsingularity 
criterion {(see Proposition \ref{thm:symmetric-completion})} which characterizes when a correction of the form $VV^T$ removes the entire kernel of a symmetric matrix.


{\subsection{Disjoint Pair Realization in a Simplex Code}
Let
$
S_k=\mathbb F_2^k\setminus\{{\bf{0}}\}.
$
For a nonzero vector \(v\in\mathbb F_2^k\), consider the involution
$
\tau_v:x\longmapsto x+v.
$
Since \(v\ne0\), \(\tau_v\) has no fixed points on \(\mathbb F_2^k\).
Hence \(\mathbb F_2^k\) is partitioned into \(2^{k-1}\) unordered
pairs \(\{x,x+v\}\).  Exactly one of these pairs is \(\{{\bf{0}},v\}\).
Therefore, among the nonzero vectors \(S_k\), the number of unordered
pairs \(\{x,y\}\) satisfying
$
x+y=v
$
is exactly \(2^{k-1}-1\).

The following lemma is a combinatorial fact needed for the existence of a column permutation for the simplex-lifting theorem. 

\begin{lemma}\label{lem13}\label{lem:disjoint-pairs}
Let \(k\ge4\) and \(1\le r\le k\).  For any nonzero vectors
$
v_1,\ldots,v_r\in\mathbb F_2^k,
$
there exist \(2r\) pairwise distinct nonzero vectors
$
x_1,y_1,\ldots,x_r,y_r\in\mathbb F_2^k
$
such that
$
x_i+y_i=v_i$ for $1\le i\le r.
$
\end{lemma}

\begin{proof}
  Suppose that mutually disjoint pairs
$
\{x_1,y_1\},\ldots,\{x_{i-1},y_{i-1}\}
$
have already been selected, and put
$
T_{i-1}=\{x_1,y_1,\ldots,x_{i-1},y_{i-1}\}.
$
Then \(|T_{i-1}|=2(i-1)\).

For the fixed nonzero vector \(v_i\), there are exactly
\(2^{k-1}-1\) unordered pairs of nonzero vectors whose sum is \(v_i\).
These pairs are mutually disjoint, since they are the orbits of the
fixed-point free involution \(x\mapsto x+v_i\), after removing the
single orbit \(\{{\bf{0}},v_i\}\).

Each previously used column in \(T_{i-1}\) belongs to at most one such
\(v_i\)-pair.  Hence at most \(2(i-1)\) of the available pairs are
excluded.  Since \(i\le r\le k\) and \(k\ge4\),
$
2(i-1)\le 2(k-1)<2^{k-1}-1.
$
Indeed, the last inequality is equivalent to
$
2^{k-1}>2k-1,
$
which holds for every \(k\ge4\).  Therefore at least one \(v_i\)-pair
remains disjoint from all previously chosen pairs.  Choosing such a
pair and proceeding inductively yields the required \(r\) mutually
disjoint pairs.
\end{proof}



}

\subsection{Nonsingularity Criterion}
Let
$
M=(m_1,m_2,\ldots,m_{n-k})
\in\mathbb F_2^{k\times (n-k)}.
$ Suppose that
$
(i_1,j_1),\ldots,(i_r,j_r)
$
are pairwise disjoint pairs of column positions, and let $\sigma$ be
the corresponding product of disjoint transpositions.  Define
$
v_\ell
=
m_{i_\ell}+m_{j_\ell},
1\le\ell\le r,
$
and put
$
V=(v_1,v_2,\ldots,v_r)
\in\mathbb F_2^{k\times r}$.

\begin{lemma}
\label{lem:multiple-swap}
With the notation above,
\[
M\sigma(M)^T
=
MM^T
+
\sum_{\ell=1}^{r}v_\ell v_\ell^T
=
MM^T+VV^T.
\]
\end{lemma}

\begin{proof}
Since the transpositions are mutually disjoint, each exchanged pair
affects a distinct pair of column positions.  Computing every pair and summing the resulting
corrections gives
\[
M\sigma(M)^T
=
MM^T
+
\sum_{\ell=1}^{r}
(m_{i_\ell}+m_{j_\ell})
(m_{i_\ell}+m_{j_\ell})^T.
\]
The final expression is exactly
$
MM^T+VV^T.
$
\end{proof}

 We are now ready to present the nonsingularity criterion, which will be used to prove {Theorem \ref{prop:lcp-completion}} and a simplex-lifting theorem (Theorem \ref{thm:simplex-lifting}).

\begin{proposition}
    \label{thm:symmetric-completion}
Let
$
B\in\mathbb F_2^{k\times k}
$
be symmetric and suppose that
$
\operatorname{rank}(B)=k-r.
$
Let
$
U\in\mathbb F_2^{k\times r}
$
have columns forming a basis of $\ker B$.
For any
$
V\in\mathbb F_2^{k\times r},
$
the matrix
$
B+VV^T
$
is non-singular if and only if
$
U^TV
$
is non-singular.
\end{proposition}
\begin{proof}
Suppose first that
$
U^TV
$
is non-singular.  Let $z\in\mathbb F_2^k$ satisfy
\begin{equation}\label{eq1}
(B+VV^T)z^T=\mathbf{0}.
\end{equation}
Since $B$ is symmetric and
$BU=\mathbf{0},$
we have $U^TB=(BU)^T=\mathbf{0}.$
Multiplying Equation \eqref{eq1} by $U^T$ from the left gives
$(U^TV)V^Tz^T=\mathbf{0}.$
Since $U^TV$ is non-singular,
$V^Tz^T=\mathbf{0}.$
Substituting this into
$(B+VV^T)z^T=\mathbf{0}$
yields
$Bz^T=\mathbf{0}.$
Thus
$z^T\in\ker B.$
Since the columns of $U$ form a basis of $\ker B$, there exists
$a\in\mathbb F_2^r$ such that
$z^T=Ua^T.$
Now
$
\mathbf{0}=V^Tz^T=V^TUa^T.
$
Since
$
V^TU=(U^TV)^T
$
is also non-singular, it follows that
$
a=\mathbf{0}.
$
Hence
$
z=\mathbf{0}.
$
Therefore
$
\ker(B+VV^T)=\{\mathbf{0}\},
$
and $B+VV^T$ is non-singular.

Conversely, suppose that $U^TV$ is singular.  Then
$
V^TU=(U^TV)^T
$
is singular as well.  Hence there exists a nonzero vector
$
a\in\mathbb F_2^r
$
such that
$
V^TUa^T=\mathbf{0}.$
Set
$
z^T=Ua^T.
$
Because $U$ has full column rank and $a\ne \mathbf{0}$, we have
$
z\ne \mathbf{0}.
$
Moreover,
$
Bz^T=BUa^T=\mathbf{0}$
and
$
V^Tz^T=V^TUa^T=\mathbf{0}.
$
Consequently,
$
(B+VV^T)z^T
=
Bz^T+V(V^Tz^T)
=\mathbf{0}.$
Thus $B+VV^T$ has a nonzero kernel vector and hence is singular.
This completes the proof.
\end{proof}

 Proposition~\ref{thm:symmetric-completion} reduces a $k\times k$
non-singularity problem to an $r\times r$ non-singularity problem,
where
$
r=\operatorname{corank}(B).
$
This reduction is especially useful when the corank is small.



\begin{corollary}
\label{cor:canonical-correction}
Under the assumptions of
Proposition~\ref{thm:symmetric-completion}, there exist columns 
$
v_1,\ldots,v_r\in\mathbb F_2^k
$
such that the matrix
$
B+VV^T
$
is non-singular, where 
$
V=(v_1,\ldots,v_r)\in \mathbb F_2^{k\times r}.
$
\end{corollary}

\begin{proof}
Since the columns of $U$ are linearly independent,
$
\operatorname{rank}(U)=r.
$
Hence
$
\operatorname{rank}(U^T)=r,
$
and therefore the linear map
$
U^T:\mathbb F_2^k\longrightarrow\mathbb F_2^r
$
is surjective.

For each standard basis column $e_i$ of $\mathbb F_2^r$, choose
$v_i\in\mathbb F_2^k$ satisfying
$
U^Tv_i=e_i.
$
Then, for
$
V=(v_1,\ldots,v_r),
$
we have
$
U^TV=I_r.
$
Proposition~\ref{thm:symmetric-completion}  implies that
$
B+VV^T
$
is non-singular.
\end{proof}


\subsection{Application to the LCP Matrix of a binary linear code}

We now specialize the preceding results to the matrix arising from a systematic generator matrix $G=[I_k:M]$. 

Define
$
B_M
=
I_k+MM^T.
$
Since $MM^T$ is symmetric,
$
B_M
$
is symmetric.
Let
$
r=\operatorname{corank}(B_M),
$
and let the columns of
$
U\in\mathbb F_2^{k\times r}
$
form a basis of
$
\ker B_M.
$

By Corollary~\ref{cor:canonical-correction}, there exist nonzero
columns
$v_1,\ldots,v_r
$
such that, with
$V=(v_1,\ldots,v_r),$
$
U^TV=I_r
$
and
$
B_M+VV^T
$
is non-singular.

{ By Lemma \ref{lem:disjoint-pairs}}, the columns of $M$ contain mutually disjoint pairs
$(x_i,y_i)$ for $1\le i\le r,$ satisfying $x_i+y_i=v_i.$
Let $\sigma$ be the product of the corresponding disjoint column
transpositions.  By Lemma~\ref{lem:multiple-swap},
$
M\sigma(M)^T
=
MM^T+VV^T.
$
Therefore
\[
\begin{aligned}
I_k+M\sigma(M)^T
&=
I_k+MM^T+VV^T=
B_M+VV^T.
\end{aligned}
\]
The right-hand side is non-singular.

We now prove the main result of this section, which is needed in the proof of the simplex-lifting theorem (Theorem \ref{thm:simplex-lifting}).  

\begin{theorem}\label{prop:lcp-completion}
Let
$
G=[I_k:M]
$
be a systematic binary generator matrix and put
$
B_M=I_k+MM^T.
$
Let
$
r=\operatorname{corank}(B_M),
$
and let the columns of $U$ form a basis of $\ker B_M$.
{We can choose} mutually disjoint pairs of columns
$
(x_i,y_i)$ for $ 1\le i\le r,$
of $M$ such that, with
$
v_i=x_i+y_i
$
and
$
V=(v_1,\ldots,v_r),
$
the matrix
$
U^TV
$
is non-singular.
Let $\sigma$ be the product of the corresponding column
transpositions.  Then
$
I_k+M\sigma(M)^T
$
is nonsingular.
\end{theorem}

\begin{proof}
By Lemma~\ref{lem:multiple-swap},
$
M\sigma(M)^T
=
MM^T+VV^T.
$
Hence
$
I_k+M\sigma(M)^T
=
B_M+VV^T.
$
The result follows immediately from
Proposition~\ref{thm:symmetric-completion}.
\end{proof}




\section{Simplex-Lifting construction: From Griesmer Seed codes to Optimal LCPs}
\label{sec:lifting}
{
In this section we establish the simplex-lifting theorem (Theorem \ref{thm:simplex-lifting}), which states that every binary Griesmer code of dimension \(k\ge4\) can be lifted to an optimal binary LCP. Furthermore, we obtain a family of optimal binary LCPs (Corollary \ref{cor:iterated-lifting}) by iterating the simplex-lifting theorem. These two results are the main structural results of this section.
}

\subsection{Adjoining One Simplex code}

We next record the effect of adjoining a binary simplex code block to a binary Griesmer code.

\begin{lemma}
\label{lem:simplex-extension} Let
$
\C_0
$
be a binary Griesmer code with generator matrix \(G_0\) and parameters $[g_2(k,d_0),k,d_0]$.
Then the matrix
$
G=[G_0\mid S_k]
$
generates a binary Griesmer code with parameters
$
[g_2(k,d_0+2^{k-1}),k,d_0+2^{k-1}].
$
\end{lemma}

\begin{proof}
Let \(a\in\mathbb F_2^k\setminus\{0\}\).  Then
$
aG=(aG_0\mid aS_k)
$
and
$
\operatorname{wt}(aS_k)=2^{k-1}.
$
Therefore
$
\operatorname{wt}(aG)=\operatorname{wt}(aG_0)+2^{k-1}.
$
Taking the minimum over all nonzero \(a\), the minimum distance of the
new code is exactly
$
d_0+2^{k-1}.
$
Its length is
$
g_2(k,d_0)+(2^k-1).
$
By Lemma~\ref{lem:griesmer-translation},
$
g_2(k,d_0+2^{k-1})
=
g_2(k,d_0)+(2^k-1).
$
Hence the code meets the Griesmer bound.
\end{proof}

For the LCP construction, it is essential that after putting the lifted generator matrix into systematic form, the simplex code block remains \emph{complete}, i.e., its columns still constitute the full set of nonzero vectors of 
$\mathbb F_2^k$.


\begin{lemma}
\label{lem:simplex-survives}
Let
$
G=[G_0\mid S_k]
$
with \(\operatorname{rank}(G_0)=k\).  Then \(G\) is equivalent, by a
coordinate permutation and an invertible row operation, to a
systematic generator matrix
$
[I_k:M]
$
such that the columns of \(M\) contain every nonzero vector of
\(\mathbb F_2^k\).
\end{lemma}

\begin{proof}
Since \(\operatorname{rank}(G_0)=k\), there exist \(k\) columns of
\(G_0\) forming an invertible \(k\times k\) matrix \(A\).  After a
coordinate permutation involving only the coordinates of \(G_0\), we
may write
$
G_0=[A\mid M_0].
$
Thus
$
G=[A\mid M_0\mid S_k].
$
Multiplying from the left by \(A^{-1}\) gives
\[
A^{-1}G
=
[I_k\mid A^{-1}M_0\mid A^{-1}S_k].
\]
Since \(A^{-1}\in\operatorname{GL}(k,2)\),
Lemma~\ref{lem:simplex-properties} implies that the columns of
\(A^{-1}S_k\) are again precisely the nonzero vectors of
\(\mathbb F_2^k\).  Hence, writing
$
A^{-1}G=[I_k:M],
$
the matrix \(M\) contains a complete simplex column set.
\end{proof}

\subsection{The Simplex-Lifting Theorem}

We can now prove the main result, called the simplex-lifting theorem, of this section.

\begin{theorem}\label{thm:simplex-lifting}
Let \(k\ge4\) and let $\C_0$ be a binary Griesmer code with parameters $[g_2(k,d_0),k,d_0]$. Then there exists an optimal binary
$
[g_2(k,d_0+2^{k-1}),k]
$
LCP with security parameter $d_0+2^{k-1}.$
\end{theorem}

\begin{proof}
Let \(G_0\) be a generator matrix of \(\C_0\) and consider
$
G=[G_0\mid S_k].
$
By Lemma~\ref{lem:simplex-extension}, \(G\) generates a binary
Griesmer code \(\C\) with parameters
$
[g_2(k,d),k,d],
d=d_0+2^{k-1}.
$
By Lemma~\ref{lem:simplex-survives}, after a coordinate permutation
and an invertible row operation we may assume that
$
G=[I_k:M],
$
where \(M\) contains a complete set of all nonzero vectors of
\(\mathbb F_2^k\) as columns.

Define
$
B_M=I_k+MM^T.
$
The matrix \(B_M\) is symmetric.  Let
$
r=\operatorname{corank}(B_M).
$
If \(r=0\), then \(B_M\) is already non-singular.  Set
$
N^T=M.
$
Then
$
I_k+MN=I_k+MM^T=B_M
$
is non-singular.

Assume now that \(r>0\).  Let
$
U\in\mathbb F_2^{k\times r}
$
have columns forming a basis of \(\ker B_M\).  Since
\(\operatorname{rank}(U)=r\), the map
$
U^T:\mathbb F_2^k\longrightarrow\mathbb F_2^r
$
is surjective.  For each standard basis vector
\(e_i\in\mathbb F_2^r\), \(1\le i\le r\), choose
$
v_i\in\mathbb F_2^k
$
such that
$
U^Tv_i=e_i.
$
Each \(v_i\) is nonzero.  Put
$
V=(v_1,\ldots,v_r).
$
Then
$
U^TV=I_r.
$
{
Because \(r\le k\) and \(k\ge4\),
Lemma~\ref{lem:disjoint-pairs} provides mutually disjoint pairs of
nonzero vectors
$
(x_i,y_i), 1\le i\le r,
$
such that
$
x_i+y_i=v_i.
$
Since \(M\) contains every nonzero vector of \(\mathbb F_2^k\), these
vectors may be chosen as columns of the complete simplex part of \(M\).

Let \(\sigma\) be the product of the corresponding disjoint column
transpositions.  By Lemma~\ref{lem:multiple-swap},
$
M\sigma(M)^T=MM^T+VV^T.
$
Consequently,
\[
I_k+M\sigma(M)^T
=
I_k+MM^T+VV^T
=
B_M+VV^T.
\]
Since
$
U^TV=I_r
$
is non-singular, Theorem \ref{prop:lcp-completion} implies that
\(B_M+VV^T\) is non-singular.
}
Define
$
N^T=\sigma(M),
$
and let \(\D\) be generated by
$
H=[N:I_{n-k}].
$
Then
$
I_k+MN=I_k+M\sigma(M)^T
$
is non-singular.  By Lemma~\ref{lem:lcp-criterion}, \((\C,\D)\) is an
LCP.

Moreover, by Corollary~\ref{cor:dual-equivalent},
$
\D^\perp \mbox{ and } \C
$
are permutation-equivalent.
Hence
$
d(\D^\perp)=d(\C)=d.
$
Since \(\C\) is a Griesmer code, we have 
$d=d_L(g_2(k,d),k).$
Therefore we have 
$
d_{\operatorname{sec}}(\C,\D)
=
\min\{d(\C),d(\D^\perp)\}
=
d,
$
and the LCP is optimal.
\end{proof}

To aid in understanding Theorem 17, we give the following example.
\begin{example}\label{ex:simplex-lifting-proof}
{\rm
Take \(k=4\) and \(d_0=8\).  The binary simplex code
\(\C_0\) has parameters
$
[g_2(4,8),4,8]=[15,4,8]
$ and generator matrix $S_4$,
so it is a Griesmer seed code.  Adjoining one simplex code block gives
$
G=[S_4\mid S_4],
$
which by Lemma~\ref{lem:simplex-extension} generates a Griesmer code
\(\C\) with parameters
$
[g_2(4,16),4,16]=[30,4,16].
$

Order the columns of the first copy of \(S_4\) so that its first four
columns are \(e_1,e_2,e_3,e_4\).  Then, after systematicization,
\[
G=[I_4:M],
\qquad
M=[R\mid S_4],
\]
where \(R\) consists of the remaining \(11\) nonzero vectors of
\(\mathbb F_2^4\), and the second \(S_4\) supplies all \(15\) nonzero
vectors.  Thus \(M\) contains a complete simplex code block.

Over \(\mathbb F_2^4\), we have $S_4S_4^T=0$
because each diagonal entry of \(S_4S_4^T\) equals
\(2^{4-1}=8\equiv0\pmod2\), and each off-diagonal entry equals
\(2^{4-2}=4\equiv0\pmod2\).  Also,
\[
RR^T
=
\sum_{v\in\mathbb F_2^4\setminus\{0,e_1,e_2,e_3,e_4\}}vv^T
=
I_4,
\]
since the sum over all nonzero \(v\) vanishes and the four omitted
rank-one terms sum to \(I_4\).  Hence
\[
MM^T=RR^T+S_4S_4^T=I_4,
\]
and therefore
\[
B_M=I_4+MM^T=I_4+I_4=O.
\]
Thus
$
r=\operatorname{corank}(B_M)=4,
$
and we may take
$
U=I_4
$
as a basis of \(\ker B_M=\mathbb F_2^4\).

Choose
$
V=I_4,
$
so that
$
U^TV=I_4
$
is nonsingular.  The four columns \(v_i=e_i\) of \(V\) are realized
by the following mutually disjoint pairs of nonzero vectors:
\[
\begin{aligned}
e_1&=e_2+(e_1+e_2),\\
e_2&=e_3+(e_2+e_3),\\
e_3&=e_4+(e_3+e_4),\\
e_4&=(e_1+e_2+e_3)+(e_1+e_2+e_3+e_4).
\end{aligned}
\]
All eight vectors involved are distinct and nonzero, and they occur as
columns of the complete simplex code block inside \(M\).  Let \(\sigma\) be
the product of the four corresponding disjoint column transpositions.
By Lemma~\ref{lem:multiple-swap},
\[
M\sigma(M)^T
=
MM^T+VV^T
=
I_4+I_4
=O.
\]
Consequently,
$
I_4+M\sigma(M)^T=I_4
$
is nonsingular.

Set
$
N^T=\sigma(M),
$
and let \(\D\) be the code generated by
$
H=[N:I_{26}].
$
Since
\[
I_4+MN=I_4+M\sigma(M)^T=I_4
\]
is nonsingular, Lemma~\ref{lem:lcp-criterion} shows that
\((\C,\D)\) is an LCP.  By Corollary~\ref{cor:dual-equivalent},
\(\D^\perp\) and \(\C\) are permutation-equivalent, so
$
d(\D^\perp)=d(\C)=16.
$
Therefore
$
d_{\operatorname{sec}}(\C,\D)
=
\min\{d(\C),d(\D^\perp)\}
=
16.
$
Since \(\C\) is a Griesmer code, this LCP is optimal.  This confirms
every step of the proof of Theorem~\ref{thm:simplex-lifting} in the
smallest admissible dimension.
}

\end{example}

The simplex-lifting theorem can be iterated indefinitely.

\begin{corollary}\label{cor:iterated-lifting}
Let \(k\ge4\) and $\C_0$ be a binary Griesmer code with parameters $[g_2(k,d_0),k,d_0]$. Then for every integer \(s\ge1\) there
exists an optimal binary
$
[g_2(k,d_0+s2^{k-1}),k]
$
LCP with security parameter
$
d_0+s2^{k-1}.
$
\end{corollary}
\begin{proof}
The case \(s=1\) is Theorem~\ref{thm:simplex-lifting}.  After one
simplex lifting, the constituent code constructed in
Theorem~\ref{thm:simplex-lifting} is itself a binary Griesmer code with
minimum distance \(d_0+2^{k-1}\) { by Lemma \ref{lem:griesmer-translation}}.  Thus the theorem may be applied
again.  Iterating this argument \(s\) times gives the stated result.
\end{proof}

The following example illustrates the simplex-lifting theorem and Corollary~\ref{cor:iterated-lifting}.

\begin{example}\label{bloveexample}
{\rm
  Recall two Belov codes with parameters $[44,6,21]$ and $[45,6,22]$.  By applying the simplex-lifting theorem, the binary Belov codes with parameters $[44,6,21]$ and $[45,6,22]$ as Griesmer seeds
yield optimal binary $[107,6,53]$ and $[108,6,54]$ LCPs with security parameters $53$ and $54$, respectively. By Corollary \ref{cor:iterated-lifting}, they generate the infinite families
$[44+63s,6]$ and $[45+63s,6]$ of optimal binary LCPs with security parameters $21+32s$ and $22+32s$ for all $s\ge1,$ respectively. 

The first few members are displayed in Table I, where $n_s$ and $d_{sec,s}$ for $1\leq s\leq 4$ are lengths and security parameters of optimal LCPs, respectively. 

\begin{table}[ht]
\centering
\caption{Infinite families of optimal binary LCPs
generated by the Belov seeds $[44,6,21]$ and $[45,6,22]$.}
\label{tab:belov-lcp-families}
\[
\begin{array}{|c|c|c||c|c|c|}
\hline
\text{Belov seed code} & s & [n_s,k,d_{sec,s}]~\text{LCP}
& \text{Belov seed code} & s & [n_s,k,d_{sec,s}]~\text{LCP}\\ \hline
[44,6,21] & 1 & [107,6,53] & [45,6,22] & 1 & [108,6,54]\\
          & 2 & [170,6,85] &            & 2 & [171,6,86]\\
          & 3 & [233,6,117]&            & 3 & [234,6,118]\\
          & 4 & [296,6,149]&            & 4 & [297,6,150]\\ \hline
\end{array}
\]
\end{table}

  }
\end{example}

We give another example with new type's of Griesmer codes constructed by Helletheth and van Tilborg \cite{T03}.

\begin{example}
\label{rem:helleseth-seed}
{\rm
The simplex-lifting theorem applies to \emph{any} binary Griesmer
code, not only to replicated simplex, Solomon--Stiffler, or Belov
codes.  Helleseth and van Tilborg \cite{T03} constructed an infinite family of
binary Griesmer codes with parameters
\[
n=2^{k}+2^{k-2}-15,
\qquad
d=2^{k-1}+2^{k-3}-8,
\qquad
k\ge7,
\]
which are not obtainable from the Solomon--Stiffler or Belov
constructions for suitable \(k\) \cite{T83,G19}.  Taking \(k=7\)
gives a binary Griesmer code with parameters
$
[145,7,72].
$
Since \(g_2(7,72)=145\), this code is a Griesmer seed to which
Theorem~\ref{thm:simplex-lifting} applies.  Adjoining one simplex code block \(S_7\) yields an optimal binary
$
[g_2(7,72+2^{6}),\;7]
=
[g_2(7,136),\;7]
$
LCP with security parameter
$
72+2^{6}=136.
$
The length is
$
g_2(7,136)=145+(2^7-1)=272,
$
so the resulting LCP has parameters \([272,7]\) and security
parameter \(136\).  
Iterating the lifting via Corollary~\ref{cor:iterated-lifting} gives an optimal binary $[145+127s,7]$ LCPs with security parameter $72+64s$ for every \(s\ge1\). 
}
\end{example}



\section{G\"uneri-type construction for an optimal binary LCP code}
\label{sec:threshold}


We have shown in Corollary~\ref{cor:iterated-lifting} that a single binary Griesmer seed code of minimum distance \(d_0\) produces an infinite sequence of optimal binary LCPs with security parameters
\[
d_0+2^{k-1},\quad
d_0+2\cdot2^{k-1},\quad
d_0+3\cdot2^{k-1},\ldots.
\]    
This arithmetic progression has common difference $2^{k-1}$ for any Griesmer seed. The purpose of this section is to develop (Theorem \ref{thm:uniform-threshold}) the Güneri-type construction with an infinite sequence of security parameters whose common difference is one. To this job, we restrict our attention to replicated simplex, Solomon–Stiffler, or Belov codes as Griesmer seed codes. We first improve the Baumert--McEliece lower bound $d \ge \left\lceil \frac{k-1}{2}\right\rceil 2^{k-1}$ for any $k\geq 1$ on the existence of Solomon--Stiffler codes to $d \ge(\left\lceil \frac{\sqrt{8k+1}-3}{2}\right\rceil-1) 2^{k-1}$ for any $k\geq4$ on the existence of replicated simplex, Solomon--Stiffler, or Belov codes. Then we establish the Güneri-type result (Theorem \ref{thm:uniform-threshold}) using the improved Baumert--McEliece lower bound and the simplex-lifting theorem.

Recalling Lemma \ref{thm:ss-belov}, we begin with the minimum distance $d_0$ of   replicated simplex, Solomon-Stiffler or Belov codes, which have form
$
d_0=h2^{k-1}-\delta\mbox{ for }
0\le \delta<2^{k-1}.
$

We regard \(h2^{k-1}\) as the minimum distance of an \(h\)-fold replicated
simplex code and call $\delta=h2^{k-1}-d_0$ the deficit. Since \(0\le \delta<2^{k-1}\), the binary expansion of the deficit \(\delta\) has the form
\[
\delta
=
2^{u_1-1}+\cdots+2^{u_t-1},
\qquad
1\le u_1<\cdots<u_t<k.
\]
Hence
\[
d_0
=
h2^{k-1}
-
\sum_{i=1}^{t}2^{u_i-1}.
\]
This is exactly the form appearing in the replicated simplex, Solomon-Stiffler, or Belov type 
existence criterion recalled in Lemma~\ref{thm:ss-belov}.  The first
condition in Lemma~\ref{thm:ss-belov} is
\begin{equation}
\sum_{i=1}^{\min\{h+1,t\}}
u_{t+1-i}
\le hk.
\label{eq:ss-condition}
\end{equation}

For
$
T=\{u_1,\ldots,u_t\}\subseteq\{1,\ldots,k-1\},
$
define
\[
\Lambda_h(T)
=
\sum_{i=1}^{\min\{h+1,t\}}u_{t+1-i}.
\]
Since the exponents are ordered as
\(u_1<u_2<\cdots<u_t\), the index \(t+1-i\) runs through the
\(\min\{h+1,t\}\) largest positions of \(T\).  Hence \(\Lambda_h(T)\)
is exactly the sum of the \(\min\{h+1,t\}\) largest elements of \(T\):
for \(t\ge h+1\) it is \(u_{t-h}+u_{t-h+1}+\cdots+u_t\), and for
\(t<h+1\) it is the sum \(u_1+\cdots+u_t\) of all elements of \(T\).
With this notation, the first condition of
Lemma~\ref{thm:ss-belov} becomes simply
$
\Lambda_h(T)\le hk.
$

We now ask: What is the minimum size of $h$ required for condition $(4)$ to be satisfied for any possible deficit $\delta$? 

We first determine the largest possible value of \(\Lambda_h(T)\).

\begin{lemma}
\label{lem:max-deficit-weight}
Let \(k\ge4\) and let \(1\le h\le k-2\).  Then
\[
\max_{T\subseteq\{1,\ldots,k-1\}}
\Lambda_h(T)
=
\frac{(h+1)(2k-h-2)}{2}.
\]
\end{lemma}

\begin{proof}
For every subset \(T\subseteq\{1,\ldots,k-1\}\), \(\Lambda_h(T)\) is the sum of at most \(h+1\)
elements of \(\{1,2,\ldots,k-1\}\).  Hence it is bounded above by the
sum of the largest \(h+1\) elements:
$
(k-h-1)+(k-h)+\cdots+(k-1).
$
This upper bound is attained for
$
T=\{k-h-1,k-h,\ldots,k-1\}.
$
Therefore
\[
\max_T\Lambda_h(T)
=
\sum_{j=k-h-1}^{k-1}j
=
\frac{(h+1)(2k-h-2)}{2}.
\]
This completes the proof.
\end{proof}



We now determine the smallest integer \(h\) such that the first condition in Lemma \ref{thm:ss-belov} holds for  every deficit $\delta$. 

\begin{proposition}
\label{prop:uniform-first-condition}
 Let \(k\ge4\).  The following statements are equivalent.
\begin{itemize}
    \item [(i)]  $\Lambda_h(T)\le hk$
in the first condition in Lemma \ref{thm:ss-belov}
holds for every subset \(T\subseteq\{1,\ldots,k-1\}\).
    \item[(ii)] $h\geq \mu(k)
:=
\left\lceil
\frac{\sqrt{8k+1}-3}{2}
\right\rceil.$ 
\end{itemize}
\end{proposition}

\begin{proof}
Suppose first that \(1\le h\le k-2\).  By
Lemma~\ref{lem:max-deficit-weight}, the maximum of \(\Lambda_h(T)\)
over all \(T\subseteq\{1,\ldots,k-1\}\) equals
$
\frac{(h+1)(2k-h-2)}2.
$
Hence \(\Lambda_h(T)\le hk\) holds for every \(T\) if and only if
\[
\frac{(h+1)(2k-h-2)}2\le hk,
\]
which is equivalent to
$(h+1)(2k-h-2)\le2hk.$
After cancellation of \(2hk\), this becomes
$2k\le(h+1)(h+2).
$

Suppose that \(h\ge k-1\).  Since every subset
\(T\subseteq\{1,\ldots,k-1\}\) has at most \(k-1\) elements,
\[
\Lambda_h(T)
=
\sum_{u\in T}u
\le
1+2+\cdots+(k-1)
=
\frac{k(k-1)}2
\le hk.
\]
Thus the condition also holds in this range.  Finally, solving
$(h+1)(h+2)\ge2k$
for \(h\) gives
\[
h\ge
\frac{\sqrt{8k+1}-3}{2}.
\]
This completes the proof.
\end{proof}

 Baumert and McEliece \cite{BM73} proved that for any $k$ and $d \ge \left\lceil \frac{k-1}{2}\right\rceil 2^{k-1}$, there exists a binary $[g(k,d),k,d]$ Solomon--Stiffler code. We extend  Baumert and McEliece's result to replicated simplex, Solomon–Stiffler, or Belov codes with an improved lower bound. 
Under the assumption $d\ge(\mu(k)-1)2^{k-1}$ for $k\ge4$, we prove the existence of binary Griesmer seed codes by replicated simplex, Solomon--Stiffler, or Belov codes, which produce optimal binary LCPs.

\begin{theorem}\label{thm:BM-improved}
Let \(k\ge4\).
For every integer
$d\ge(\mu(k)-1)2^{k-1},$
there exists a binary Griesmer code with parameters
\([g_2(k,d),k,d]\) that is a replicated simplex code, a
Solomon--Stiffler code, or a Belov code.
\end{theorem}

\begin{proof}
If \(d=(\mu(k)-1)2^{k-1}\), the \((\mu(k)-1)\)-fold replicated
simplex code is a binary \([g_2(k,d),k,d]\) Griesmer code.

Suppose \(d>(\mu(k)-1)2^{k-1}\).  Write
\[
d=h2^{k-1}-\delta,
\qquad
h=\left\lceil\frac{d}{2^{k-1}}\right\rceil,
\qquad
0\le\delta<2^{k-1}.
\]
Since \(d>(\mu(k)-1)2^{k-1}\), we have
\(h=\lceil d/2^{k-1}\rceil\ge\mu(k)\).  If \(\delta=0\), the
\(h\)-fold replicated simplex code is a Griesmer code with distance
\(d\).  If \(\delta>0\), write the binary
expansion
\[
\delta=\sum_{i=1}^{t}2^{u_i-1},
\qquad
1\le u_1<\cdots<u_t<k .
\]
Since \(h\ge\mu(k)\),
Proposition~\ref{prop:uniform-first-condition} gives
\[
\sum_{i=1}^{\min\{h+1,t\}}u_{t+1-i}\le hk .
\]
Hence the first condition in Lemma~\ref{thm:ss-belov} holds, and a
binary \([g_2(k,d),k,d]\) Griesmer code of Solomon--Stiffler or Belov
type exists.
\end{proof}

We now combine the preceding theorem with the simplex-lifting theorem. The Griesmer seed codes arise from replicated simplex, Solomon-Stiffler, or Belov codes.

\begin{theorem}\label{thm:uniform-threshold}
{\rm 
Let \(k\ge4\).
Then for every positive integer
$
d\ge\mu(k)2^{k-1},
$
there exists an optimal binary
$
[g_2(k,d),k]
$
LCP with security parameter \(d\). 
}
\end{theorem}
\begin{proof}

We first treat the boundary case \(d=\mu(k) 2^{k-1}\).  Set
$
d_0=(\mu(k)-1)2^{k-1}.
$
The \((\mu(k)-1)\)-fold replicated simplex code is a binary Griesmer code
with minimum distance \(d_0\).  By Theorem~\ref{thm:simplex-lifting},
there exists an optimal binary
$
[g_2(k,d_0+2^{k-1}),k]
$
LCP with security parameter
$
d_0+2^{k-1}=d.
$

Next suppose that \(d>\mu(k) 2^{k-1}\).  Set
$
d_0=d-2^{k-1}.
$
Then
$
d_0>(\mu(k)-1)2^{k-1}.
$ By Theorem \ref{thm:BM-improved}, there exists a binary Griesmer
code
$
C_0=[g_2(k,d_0),k,d_0].
$
Applying Theorem~\ref{thm:simplex-lifting} to \(C_0\) yields an optimal
binary
$
[g_2(k,d_0+2^{k-1}),k]
$
LCP with security parameter
$
d_0+2^{k-1}=d.
$
This proves the result.
\end{proof}

{
We compare Theorem \ref{thm:uniform-threshold} with  Corollary~\ref{cor:iterated-lifting}.
\begin{example}
    {\rm
    
    In Example \ref{bloveexample}, by using the simplex-lifting theorem, we constructed  optimal LCPs $[107,6,53]$ and $[108,6,54]$ with security parameters $53$ and $54$ from the Belov
seed codes \([44,6,21]\) and \([45,6,22]\), respectively. However, Theorem~\ref{thm:uniform-threshold} gives optimal binary
LCPs with parameters $[g_2(6,d_{sec}),6,d_{sec}]$  for all the security parameters  $d_{sec}\ge 64,$ which is not covered by Corollary~\ref{cor:iterated-lifting}. Therefore Theorem \ref{thm:uniform-threshold} and  Corollary~\ref{cor:iterated-lifting} play complementary roles.
}
\end{example}

We compare Theorem \ref{thm:uniform-threshold} with G\"uneri's theorem (\textbf{Result A}).

\begin{example}
\label{rem:same-parameters-not-equivalent}
{\rm
 We give in-equivalent optimal binary $[195,6]$ LCPs with the same security parameter $97$.
We illustrate this with a Solomon-Stiffler code for dimension \(k=6\) and minimum distance \(d=97\).

Since
$g_2(6,97)
=
97+49+25+13+7+4
=
195,
$
both constructions below yield binary \([195,6,97]\) Griesmer codes.

\smallskip
\noindent\emph{G\"uneri's theorem:}
Write
$
97=4\cdot2^{5}-31,
31=2^{4}+2^{3}+2^{2}+2^{1}+2^{0},
$
so that \(h=4\) and \(T=\{1,2,3,4,5\}\).  The condition
\(\sum_{i=1}^{t}u_i=15\le hk=24\) holds, so Lemma~\ref{lem2} yields
the Solomon--Stiffler code
\[
\C_A
=
S_6(4)\setminus\bigl(U_1\cup U_2\cup U_3\cup U_4\cup U_5\bigr),
\qquad
\dim U_i=i,
\]
with parameters
$n=4\cdot63-\sum_{i=1}^{5}(2^i-1)=195
$ and $d=4\cdot32-\sum_{i=1}^{5}2^{i-1}=97.$
 By G\"uneri's theorem, there exists an optimal binary \([195,6,97]\) LCP with security parameter $97$.

\smallskip
\noindent\emph{Our Theorem~\ref{thm:uniform-threshold}:}
Take the seed distance
$
d_0=d-2^{5}=97-32=65 .
$
Since \(65=3\cdot2^{5}-31\) with the same exponent set
\(T=\{1,2,3,4,5\}\), the first condition in
Lemma~\ref{thm:ss-belov} reads
\[
u_2+u_3+u_4+u_5=2+3+4+5=14\le hk=18,
\]
and hence Theorem~\ref{thm:BM-improved} provides a binary Solomon-Stiffler seed code
\[
\C_0=[g_2(6,65),6,65]=[131,6,65].
\]
Adjoining one simplex code block \(S_6\) gives
$
G_B=[G_0\mid S_6],
\C_B=[195,6,97].
$
By Theorem \ref{thm:uniform-threshold},  there exists an optimal binary \([195,6,97]\) LCP with security parameter $97$.

\smallskip
\noindent\emph{Two optimal binary $[195,6,97]$ LCPs codes constructed are not equivalent:}
Every nonzero codeword of \(\C_B\) has the form
$
aG_B=(aG_0\mid aS_6), \mbox{ and }
\operatorname{wt}(aG_B)=\operatorname{wt}(aG_0)+32,
$
so the last \(63\) coordinates of every codeword of \(\C_B\) form a simplex code block of weight exactly \(32\).  By contrast,
\(\C_A\) is obtained from \(S_6(4)\) by deleting five subspaces that are distributed over the four simplex blocks; consequently no set of
\(63\) coordinate positions of \(\C_A\) restricts to a simplex code block on every nonzero codeword.  Hence \(\C_A\) and \(\C_B\)
have different weight distributions and are not
permutation-equivalent, although both are \([195,6,97]\) Griesmer codes. 
}
\end{example}

\begin{remark}
    {\rm 
Let $k\geq 5$. We compare our coefficient
$\mu(k)=\left\lceil \frac{\sqrt{8k+1}-3}{2}\right\rceil$ in the
threshold on the security parameter with the coefficient
$\gamma(k)=\left\lceil \frac{k-1}{2}\right\rceil$ in the previously
known Solomon--Stiffler threshold due to Baumert–McEliece. It is easily checked
that $\mu(k)\le \gamma(k)$ for all $k\geq 4$. To compare the two
coefficients more precisely, it is convenient to examine
$\gamma(k)$ and $\mu(k)$ according to the
range of $k$: As \(k\to\infty\),
$
\mu(k)
=
\sqrt{2k}-\frac32+O(1),
$
and
$
\gamma(k)
=
\frac{k}{2}+O(1).
$
Hence the coefficient in our threshold
is reduced from linear order in \(k\) to square-root order, see Table III. 
Thus
\[
\frac{\mu(k)}
{\gamma(k)}
\sim
\frac{2\sqrt2}{\sqrt{k}}
\longrightarrow0.
\]
In particular, for \(k=10\), Baumert–McEliece threshold is
$
d_{sec}\geq5\cdot2^9=2560,
$
and our improved threshold applies to every $d_{sec}\ge3\cdot2^9=1536.$  Consequently, the optimal binary LCPs in Theorem~\ref{thm:uniform-threshold} cover a wider range of security parameters than those of Güneri.

\begin{table}[ht]
\centering
\caption{Comparison of two threshold
coefficients $\gamma(k)$ and
$\mu(k)$}
\label{tab:mu-comparison}
\[
\begin{array}{|c|c|c||c|c|c|}
\hline
k&
\gamma(k)&
\mu(k)&k&
\gamma(k)&
\mu(k)
\\ \hline
4&2&2&11&5&4\\
5&2&2&12&6&4\\
6&3&2&13&6&4\\
7&3&3&14&7&4\\
8&4&3&15&7&4\\
9&4&3&16&8&5\\
10&5&3&17&8&5\\
\hline
\end{array}
\]
\end{table}

    }
    
\end{remark}

The values of \(\mu(k)\) admit a useful equivalent description.

\begin{proposition}
\label{cor:triangular-mu}
For a positive integer \(m\), \(\mu(k)=m\) if and only if
\[
\frac{m(m+1)}2
<
k
\le
\frac{(m+1)(m+2)}2.
\]
\end{proposition}
\begin{proof}
The equality \(\mu(k)=m\) means
\[
m-1
<
\frac{\sqrt{8k+1}-3}{2}
\le m.
\]
The right inequality is equivalent to
$
2k\le(m+1)(m+2),
$
whereas the left inequality is equivalent to
$
2k>m(m+1).
$
Dividing by \(2\) gives the stated result.
\end{proof}

For example,
$
\mu(k)=3 \text{ for }7\le k\le10,
$
and
$
\mu(k)=4 \text{ for }11\le k\le15.
$

\section{Conclusion}\label{sec:conclusion}
{
The main result of this paper is twofold: two generic constructions for LCPs from Griesmer codes.  

1) We developed a general simplex-lifting method for constructing optimal binary LCPs from binary Griesmer seed codes.
This result shows that every binary Griesmer seed code with parameters $[g_2(k,d_0),k,d_0],$  where $k\ge4,$ can be lifted to an optimal binary LCP with security parameter
$d_0+2^{k-1}.$
After multiple iterations, a 
Griesmer seed code with minimum distance \(d_0\) generates a family of optimal binary LCPs with security parameters
$d_0+s2^{k-1}$ for all $s\ge1.$

The key point is that after adjoining one  simplex code and
putting the resulting generator matrix into systematic form, the
nonsystematic part still contains all nonzero vectors of
\(\mathbb F_2^k\).  This complete set of columns provides enough
flexibility to correct the kernel of
$
I_k+MM^T.
$
If
$
r=\operatorname{corank}(I_k+MM^T),
$
then \(r\) suitable correction vectors can  eliminate the entire
kernel.  For \(k\ge4\), these correction vectors can be realized
simultaneously as sums of mutually disjoint pairs of simplex columns.
Interchanging the columns in these pairs yields a column permutation
\(\sigma\) for which
$
I_k+M\sigma(M)^T
$
is non-singular.    


2) We improved the Baumert--McEliece lower bound $d \ge \left\lceil \frac{k-1}{2}\right\rceil 2^{k-1}$ for any $k\geq 1$ on the existence of Solomon--Stiffler codes to $d \ge(\left\lceil \frac{\sqrt{8k+1}-3}{2}\right\rceil-1) 2^{k-1}$ for any $k\geq4$ on the existence of replicated simplex, Solomon--Stiffler, or Belov codes. Using the improved Baumert--McEliece lower bound and the simplex-lifting theorem, we obtained that for every \(k\ge4\) and every $d\ge\left\lceil \frac{\sqrt{8k+1}-3}{2}\right\rceil 2^{k-1},$ there exists an optimal binary $[g_2(k,d),k]$ LCP with security parameter \(d\). 

}





\section*{Use of generative AI.} During the preparation of this manuscript, ChatGPT was used as an editorial aid for linguistic and expository revision, notational consistency, and LaTeX formatting. All mathematical ideas, results, and proofs are entirely the authors’ own work.

\end{document}